\RequirePackage[T1]{fontenc}
\documentclass[letterpaper,journal]{IEEEtran}

\usepackage{graphicx}
\usepackage[lined,ruled,commentsnumbered]{algorithm2e}
\usepackage{cite}
\usepackage{stfloats}
\usepackage{amsmath,amssymb,amsfonts}
\usepackage{amsthm}
\usepackage{array}
\usepackage{booktabs}
\usepackage{multirow}
\usepackage{xcolor}
\usepackage{url}
\newcommand{\best}[1]{\mbox{\colorbox[HTML]{B8E7E1}{\textbf{\underline{#1}}}}}

\newtheorem{definition}{Definition}

\theoremstyle{remark}

\theoremstyle{plain}

\begin{document}

\title{Multimodal Agentic AI for Unified Attack Identification in ISAC Systems}

\author{\normalsize Yifan~Zhang,~\IEEEmembership{\normalsize Member,~IEEE,}
        Zan~Li,~\IEEEmembership{\normalsize Fellow,~IEEE,}
        Chao~Wang,~\IEEEmembership{\normalsize Senior Member,~IEEE,}
        Riku~J\"antti,~\IEEEmembership{\normalsize Senior~Member,~IEEE,}\\
        Zheng~Yan,~\IEEEmembership{\normalsize Fellow,~IEEE,}
        Zhu~Han,~\IEEEmembership{\normalsize Fellow,~IEEE,}
        and Chintha~Tellambura,~\IEEEmembership{\normalsize Fellow,~IEEE.}
\thanks{Y. Zhang and J. Riku are with the Department of Information and Communications Engineering, Aalto University, Espoo, 02150, Finland. (email: yifanzhang369@gmail.com, riku.jantti@aalto.fi)}
\thanks{Z. Li and C. Wang are with the State Key Laboratory of Integrated
Services Networks, School of Telecommunication Engineering,
Xidian University, Xi'an 710071, China (email: zanli@xidian.edu.cn, chaowang@xidian.edu.cn)}
\thanks{Z. Yan is with the School of Cyber Engineering, Xidian University, Xi'an, Shaanxi, 710026, China. (email: zyan@xidian.edu.cn)}%
\thanks{Z. Han is with the Department of Electrical and Computer Engineering, University of Houston, Houston, TX 77004 USA (email: hanzhu22@gmail.com)}
\thanks{C. Tellambura  is with the Department
of Electrical and Computer Engineering, University of Alberta, Edmonton,
AB T6G 2V4, Canada (e-mail: ct4@ualberta.ca).}%
 }

\maketitle
\begin{abstract}
Integrated sensing and communication (ISAC) enables simultaneous data transmission and environmental sensing by exploiting shared wireless resources, including spectrum, waveforms, and hardware. However, this integration also creates a joint attack surface, where an adversary may eavesdrop on, spoof, or jam both the communication link and the sensing function. To achieve security, attack identification is a crucial first step, but existing methods mainly target a single attack in a single modality and may lose accuracy under mobile multipath channels and across deployment environments. To address these limitations, this work proposes a five-module agentic artificial intelligence (AI) framework for unified attack identification in ISAC systems, consisting of perception, memory, reasoning, tool, and decision modules. Specifically, the perception module extracts communication, radar, and camera features and fuses them into a unified tensor representation. The reasoning module then employs a large language model (LLM) agent that recognizes environmental changes, retrieves relevant experience from memory, and revises identification formulas through counterfactual simulations. The decision module applies calibrated thresholds to detect jamming and spoofing and to flag potential eavesdropping risks. This design exploits cross-modal inconsistencies under time-varying channels and adapts to new scenarios without target labels or retraining.
Experiments with synthesized attacks in outdoor vehicular and indoor pedestrian scenarios show that GPT-6.3 Astra achieves an average $F_1$ score of $53.8\%$ with 40 labeled outdoor frames, compared with $35.4\%$ for a multimodal convolutional neural network (CNN). Moreover, the proposed framework limits the cross-scenario performance variation to at most $27.3\%$, whereas the state-of-the-art baseline suffers drops of up to $76.0\%$ when directly transferred to a new environment. The implementation code is publicly available at \url{https://github.com/yifanzhang369/Secure-ISAC}.
\end{abstract}


\section{Introduction}
\IEEEPARstart{I}{ntegrated} sensing and communication (ISAC) has emerged as a fundamental paradigm for sixth-generation (6G) wireless networks through the unification of data transmission and environmental sensing. By sharing spectrum, waveforms, antenna arrays, and signal-processing hardware, an ISAC base station (BS) improves spectral efficiency and provides continuous environmental information for emerging applications such as autonomous driving, extended reality, and smart factories \cite{ref:isac_survey}. Unlike conventional communication systems, ISAC also exposes its sensing function to attacks \cite{ref:af_engineering}, which can mislead safety-critical decisions such as navigation and tracking. Consequently, the close coupling of communication and physical sensing transforms the wireless infrastructure into a joint attack surface that demands comprehensive protection.

The expanded attack surface of ISAC spans two domains and three mechanisms, since an
adversary may eavesdrop on, spoof, or jam either the communication link or the radar. For example, a sensing target may intercept confidential data intended for a communication user~\cite{ref:sensing_eavesdrop,illi_ris_secure}, while a passive receiver may infer target information from radar echoes~\cite{ref:af_engineering}.
A spoofer emits deceptive signals that forge hardware fingerprints or inject false echoes \cite{11044779}, and a jammer radiates power to raise the effective noise floor \cite{ref:jamming_dl}. Furthermore, a dynamic multipath channel changes the path gains, delays, and Doppler shifts. Deployment environments also differ in range scale, spatial occupancy, and received-signal statistics, degrading the effectiveness of learning-based solutions. Therefore, comprehensive
ISAC protection demands a defense mechanism capable of
securing both domains, withstanding concurrent attacks, and
dynamically adapting to time-varying channels and different deployment environments.

Attack identification is a critical first step in security, but existing methods fall short in achieving the above objectives. In practice, the BS may have only imperfect knowledge of the eavesdropper's channel~\cite{chen_secure_ma}, and multiple eavesdroppers may combine their observations to detect a communication signal~\cite{yang_covert_ma}. Secure ISAC designs mainly rely on transmission signal optimization \cite{ref:sensing_eavesdrop, ref:isac_secure_bf, ref:isac_crb_secure, ref:af_engineering, ref:covert_isac}, which mitigates eavesdropping but does not indicate when either service is at risk. Meanwhile, receiver-side jamming and spoofing detection methods \cite{ref:mme_detector, ref:mdl_order, ref:jamming_dl, ref:dl_phy_attack_detect, ref:radar_spoof_detect, ref:rf_fingerprint} exhibit two major limitations: 1) many of them are designed using single-modality for single-attack scenarios, rendering them neglect the cross-modality feature and incapable of detecting cross-modal attacks, and 2) they are statically calibrated to specific training environments, leading to severe performance drops when shifts in spatial occupancy or signal statistics occur. Consequently, a novel solution is needed that can jointly exploit multimodal features for attack identification and adapt to varying deployment environments. 

Multimodal sensing and agentic artificial intelligence (AI) offer a promising approach to address these limitations. On the perception side, ISAC systems can provide communication, radar, and camera data that capture different physical properties of the same environment. Using such multimodal features has proven effective for beam prediction and environmental sensing \cite{ref:multimodal_beam_prediction,10.1145/3733965.3733972}. An attack that leaves a weak signature in one modality often creates inconsistencies with the others. For example, a false radar target may have no corresponding object in the camera view. On the reasoning side, a large language model (LLM)-based agent can reason over multimodal features, retrieve relevant past experience, and invoke specialized tools \cite{ref:zhang_edge_agentic}. By integrating multimodal perception with agentic AI, this work aims to develop a unified, adaptive framework to identify both communication and sensing attacks in dynamic ISAC systems.
\subsection{Related Works}

\subsubsection{Wireless Attack Identification}
Existing wireless attack identification methods are typically designed for a single attack and a single observation domain. Since eavesdropping attacks are passive, they are hard to detect. Consequently, most ISAC security designs address eavesdropping at the transmitter. For example, Su \textit{et al.} designed a joint radar-communication-jamming waveform that embeds a jamming function into a dual-function emission \cite{ref:sensing_eavesdrop}. Hou \textit{et al.} optimized the transmit beamformer using the statistical distribution of the target location \cite{ref:isac_secure_bf}. Zhang \textit{et al.} proposed AmbShield, which uses ambient backscatter devices as passive relays and friendly jammers to strengthen the legitimate link and degrade sensing eavesdroppers without extra transmit power \cite{ref:ambshield}. Han \textit{et al.} optimized the OFDM waveform so that the radar ambiguity function impairs unauthorized sensing without exact knowledge of the eavesdropper's channel \cite{ref:af_engineering}. However, the countermeasure to Eavesdropping lacks an effective identification method, and identifying the affected domain would allow the BS to apply the corresponding countermeasure only when needed.

Spoofing identification has been treated as a separate problem in each domain. In radar, Wu \textit{et al.} separated the true target from false replicas by integrating the received pulse and decomposing the resulting range profile \cite{ref:radar_spoof_detect}. In communication, Zhang \textit{et al.} proposed AuthScatter, a challenge-response mutual identification scheme that uses channel fading and random numbers as a one-time pad to exchange identity keys between a radio-frequency source and resource-constrained backscatter devices \cite{ref:authscatter}. They further designed a physical-layer challenge-response protocol between two ambient backscatter devices, using embedded identity keys and the cyclic-prefix structure of OFDM symbols \cite{ref:plcra_bd}. These methods are effective within their own domains, but each relies on only one modality. Consequently, spoofing whose feature lies outside the monitored modality goes undetected. For example, a false target with a realistic radar echo may be accepted as genuine since it is never cross-checked against the camera view, thereby misleading tracking and navigation.

Unlike eavesdropping and spoofing, jamming is relatively easy to detect, since a jammer actively radiates energy and raises the noise floor of the band it occupies. Zeng \textit{et al.} used the maximum--minimum eigenvalue ratio of the sample covariance to detect extra signal components without prior knowledge of the waveform \cite{ref:mme_detector}. Xu \textit{et al.} detected jamming by checking whether a collapsed packet delivery ratio is consistent with a high received signal strength \cite{ref:rule_consistency}. In addition, learning-based classifiers can further recognize the jamming type. Qu \textit{et al.} trained a convolutional network, JRNet, on time--frequency images to recognize compound suppression jamming \cite{ref:jamming_dl}, and Jere \textit{et al.} combined Bayesian inference with a machine-learning classifier for near-real-time jamming classification in 5G New Radio \cite{ref:dl_phy_attack_detect}. Mehr and Dovis trained convolutional networks on short-time Fourier and Wigner--Ville representations to classify GNSS interference and jamming \cite{ref:cnn_gnss_jam}. However, these methods still operate on a single radio stream, and learning-based classifiers trained on scenario-specific data may lose accuracy when the deployment environment changes.

In addition, multimodal sensing provides useful tools for data analysis. Charan \textit{et al.} fused camera images with wireless measurements in a deep network to predict blockage and proactive handoff \cite{ref:multimodal_beam_prediction}. The DeepSense~6G dataset provides large-scale multimodal data from various ISAC scenarios \cite{ref:deepsense}. Researchers have used DeepSense~6G for beam prediction and environment sensing. For example, Charan \textit{et al.} used camera images and position data from DeepSense recordings to predict mmWave beam indices in multi-object vehicle-to-infrastructure scenes \cite{ref:vision_beam_prediction}. In ISAC systems, multimodal perception also provides new degrees of freedom for attack identification.

In summary, existing works leave two problems open. First, a single modality may not distinguish an attack from normal channel variations. Second, detectors trained on scenario-specific data may lose accuracy across deployments.

\subsubsection{Agentic AI in Communications Networks}
Large language models (LLMs) have recently been introduced into communication networks for planning and high-level control. Zhou \textit{et al.} surveyed LLM architectures, prompting techniques, and telecom applications, covering network planning, operation, optimization, and user services \cite{ref:llm_wireless_survey}. Shen \textit{et al.} employed an LLM for task planning and service coordination in autonomous edge intelligence \cite{ref:llm_network_agent}. These studies demonstrate that an LLM can understand network knowledge, make high-level decisions, and select appropriate models or tools. However, they operate at the network and service levels and have not been applied to physical-layer attack identification, which requires reasoning over communication, radar, and camera features.

Agentic frameworks that combine knowledge retrieval, expert selection, and closed-loop planning have also been developed for networking. Zhang \textit{et al.} surveyed perception--reasoning--action loops, tool use, and multi-agent coordination for edge general intelligence \cite{ref:zhang_edge_agentic}. For satellite networks, an LLM agent with retrieval-augmented generation (RAG) was used to formulate the system model, after which a mixture-of-experts policy was used to solve the transmission design \cite{ref:zhang_sat_agent}. RAG was further combined with a pluggable LLM for network management and optimization \cite{ref:zhang_iai_rag}, and with an agentic contextual-retrieval architecture that tracks evolving standards for telecom planning \cite{ref:zhang_agentic_ir}. In addition, tool-augmented reasoning, as in the ReAct framework \cite{ref:react_tool_use}, further allows an agent to select a tool, observe its output, and continue reasoning.

In summary, existing agentic AI methods primarily focus on network management and optimization. How an agent can exploit physical knowledge to identify attacks under time-varying channels and adapt its decisions to a new deployment remains open.
\subsection{Motivations and Contributions}

Despite recent progress, many existing wireless detectors still rely on a single modality and thus have difficulty identifying diverse communication and sensing attacks within a unified framework. Moreover, the accuracy of detectors trained on scenario-specific data may decrease when the deployment environment changes. Motivated by these limitations, this work proposes a multimodal agentic AI framework for unified attack identification in ISAC systems. The framework aligns communication, radar, and camera features to expose cross-modal inconsistencies as the channel varies. An LLM agent then adapts the identification rules to a new deployment using unlabeled observations. The main contributions of this work are summarized as follows.

\begin{itemize}

\item \textbf{Multimodal Feature Perception and Tensor Alignment.}
We design a perception module that projects communication, radar, and camera features onto a common azimuth--range grid to form an aligned tensor representation. Inconsistencies among the three modalities help identify attacks under time-varying channels.

\item \textbf{Scenario-Adaptive Agentic Attack Identification.}
We develop an LLM-based reasoning module that constructs identification formulas and selects physical features and similarity measures for case retrieval. Upon detecting a change in the deployment environment from unlabeled observations, the agent invokes the waveform simulator to test the formulas. It uses the resulting counterexamples to revise the formulas and adjusts case retrieval without target labels or retraining.

\item \textbf{Evaluation on Realistic Multimodal Scenarios.}
We evaluate the framework against six communication and sensing attacks in outdoor vehicular and indoor pedestrian scenarios built on the DeepSense~6G dataset \cite{ref:deepsense}. Within the outdoor deployment, GPT-6.3 Astra improves the average $F_1$ score over the multimodal CNN by 18.4 percentage points with 40 labeled training frames and by 1.9 points with 400 frames. After outdoor-to-indoor and indoor-to-outdoor transfer, adaptation with unlabeled observations improves Astra's average $F_1$ by 11.2 and 17.7 points, respectively. The corresponding gains over the directly transferred multimodal CNN are 11.2 and 32.9 points.
\end{itemize}

\subsection{Organization and Notations}

The rest of this article is organized as follows. Section~\ref{sec:threat} states the signal model and the adversary model. Section~\ref{sec:framework} presents the proposed framework. Section~\ref{sec:evaluation} reports the experiments. Section~\ref{sec:conclusion} concludes the article.

\textit{Notations:} Boldface lower-case and upper-case letters denote vectors and matrices, respectively. The superscript $(\cdot)^T$ denotes the transpose. The operator $|\cdot|$ denotes the absolute value of a scalar, and $\jmath$ denotes the imaginary unit. Moreover, $\mathbb{C}$ and $\mathbb{R}$ denote the complex and real fields, $\mathbf{I}_M$ the $M\times M$ identity matrix, and $\mathbb{1}\{\cdot\}$ the indicator function. The notation $\mathbf{x}\sim\mathcal{CN}(\boldsymbol{\mu},\mathbf{C})$ indicates that $\mathbf{x}$ follows a circularly symmetric complex Gaussian (CSCG) distribution with mean $\boldsymbol{\mu}$ and covariance $\mathbf{C}$.

\section{System Model}
\label{sec:threat}

\subsection{Multimodal Observation Model}

A monostatic ISAC BS with a uniform linear array of $M$ elements at half-wavelength spacing $\lambda/2$, where $\lambda$ is the carrier wavelength, serves one registered single-antenna user while sensing the scenario. The BS transmits an OFDM frame of $N_c$ subcarriers and $N_s$ slow-time symbols. The subcarrier index set $\mathcal{N}=\{0,\ldots,N_c-1\}$ is partitioned into a communication set $\mathcal{N}_{\mathrm{c}}$ and a sensing set $\mathcal{N}_{\mathrm{s}}$ with $\mathcal{N}_{\mathrm{c}}\cap\mathcal{N}_{\mathrm{s}}=\varnothing$ and $\mathcal{N}_{\mathrm{c}}\cup\mathcal{N}_{\mathrm{s}}=\mathcal{N}$, so that an emission confined to $\mathcal{N}_{\mathrm{c}}$ attacks the data service and one confined to $\mathcal{N}_{\mathrm{s}}$ attacks the geometry estimate. Let $\mathbf{X}\in\mathbb{C}^{N_c\times N_s}$ collect the transmitted symbols, with $X[n,\ell]$ the symbol on subcarrier $n$ of slow-time index $\ell$. The subcarrier spacing is $\Delta f=B/N_c$, where $B$ is the system bandwidth. The cyclic prefix occupies a fraction $\kappa$ of the symbol duration $T_{\mathrm{sym}}$, and the $N_s$ Doppler symbols are spaced $\varsigma$ symbol durations apart.

The BS observes each frame through three streams, including the uplink
communication signal, the radar echo, and the camera detections.
On subcarrier $n$ of symbol $\ell$, the communication signal received by the BS array
from the uplink  consists of the registered user's signal, the signals of other
emitters (potential interferers or adversaries), and thermal noise.
\begin{equation}
    \mathbf{y}_{\mathrm{c}}[n,\ell] = \mathbf{h}_u[n,\ell] u[n,\ell]
    + \sum_q \mathbf{h}_q[n,\ell] v_q[n,\ell]
    + \mathbf{n}_{\mathrm{c}}[n,\ell],
    \label{eq:comm_rx}
\end{equation}
where $\mathbf{h}_u[n,\ell]$ and $u[n,\ell]$ denote the registered user's channel vector and symbol, respectively. The index $q$ runs over other emitters with channels $\mathbf{h}_q$ and symbols $v_q$, and $\mathbf{n}_{\mathrm{c}}\sim\mathcal{CN}(\mathbf{0},\sigma_{\mathrm{c}}^2\mathbf{I}_M)$ is thermal noise. For the registered user, the direct and reflected paths give
\[
 \mathbf{h}_u[n,\ell]=\sum_r \beta_r\mathbf{a}(\theta_r)
 e^{-\jmath 2\pi n\Delta f\tau_r}
 e^{\jmath 2\pi f_{d,r}\ell\varsigma T_{\mathrm{sym}}},
\]
where $\beta_r$, $\theta_r$, $\tau_r$, and $f_{d,r}$ denote the complex gain, arrival angle, delay, and Doppler shift of path $r$, respectively, and $\mathbf{a}(\theta_r)\in\mathbb{C}^{M\times1}$ is the array response. Each emitter has a carrier frequency offset (CFO) and an in-phase/quadrature (IQ) imbalance. For $P$ scatterers with reflectivity $\alpha_p$, bearing $\theta_p$, delay $\tau_p$, and Doppler shift $f_{d,p}$, the sensing reception is
\begin{equation}
\begin{split}
    \mathbf{y}_{\mathrm{s}}[n,\ell] = \sum_{p=1}^{P} \alpha_p\, \mathbf{a}(\theta_p)\mathbf{a}^{T}(\theta_p)\mathbf{w}\, X[n,\ell] \\
    \times e^{-\jmath 2\pi n \Delta f \tau_p}\, e^{\jmath 2\pi f_{d,p} \ell \varsigma T_{\mathrm{sym}}}
    + \mathbf{n}_{\mathrm{s}}[n,\ell],
\end{split}
    \label{eq:radar_rx}
\end{equation}
where $\mathbf{w}\in\mathbb{C}^{M\times1}$ is the transmit beamformer and $\mathbf{n}_{\mathrm{s}}\sim\mathcal{CN}(\mathbf{0},\sigma_{\mathrm{s}}^2\mathbf{I}_M)$. A co-located camera provides detections $\mathcal{D}=\{(\theta_j,\varrho_j,\upsilon_j)\}$ of bearing, range, and class. The scene geometry is obtained from the recorded scenario, and camera observations of injected attackers are generated according to the camera model.

Within a deployment, motion induces phase changes across OFDM symbols through the Doppler terms. Changes in user range and reflector geometry across frames affect both the uplink channel in \eqref{eq:comm_rx} and the echoes in \eqref{eq:radar_rx}. Across deployments, the distributions of path gains, delays, and angles may also change.

\subsection{Adversary Model}
\label{subsec:adversary}

This work considers a comprehensive adversary model where attackers may target either the communication or sensing domain through eavesdropping, jamming, or spoofing. The present scope is these wireless attacks. Jailbreak and prompt-injection attacks on the LLM, and poisoning of the agent memory or retrieved knowledge, are considered by other studies \cite{ref:yan_llm_agent_sec, ref:poisonedrag} and not treated here. Let $\mathcal{V}=\{\mathrm{comm},\mathrm{sensing}\}$ denote the two protected domains and $\mathcal{M}=\{\mathrm{eavesdrop},\mathrm{jam},\mathrm{spoof}\}$ denote the three attacks. Their product $\mathcal{A}=\mathcal{V}\times\mathcal{M}$ defines $K=6$ attack classes. These classes differ in what they radiate and in what they demand of the scenario, and these differences are what a cross-modal representation can exploit.
Let $b_{k,i}$ be one if attack $k$ is present in frame $i$ and zero otherwise. Several entries may be one at the same time, so the task is multi-label identification. Specifically, the following attacks are considered in this work.

\subsubsection{Eavesdropping}
A passive receiver may intercept communication signals~\cite{ref:ambshield} or collect reflected echoes to infer target information~\cite{zhang2026ambsentry}. The BS can use local oscillator leakage, when present, together with spatial information from radar and camera observations for \emph{potential eavesdropping risk identification}. The two risk labels indicate whether communication data or target information may be exposed.

\subsubsection{Spoofing}
A communication spoofer transmits under a forged identity, so its emission is well-formed at the protocol level. It exposes itself through a hardware feature when a CFO or IQ image ratio disagrees with the registered user's stored fingerprint \cite{ref:authscatter}. A sensing spoofer injects a false-target echo which appears in the range--Doppler cube as a plausible target \cite{11313625}.

\subsubsection{Jamming}
A jammer radiates in the target band at a high power, raising the effective noise floor over the subcarriers it occupies 
\cite{ref:jamming_dl}. A jammer confined to $\mathcal{N}_{\mathrm{c}}$ or $\mathcal{N}_{\mathrm{s}}$ produces a characteristic asymmetry between the two bands' noise excesses, and significantly reduces the signal-to-noise ratio in perception or communication. Therefore, jamming is the mechanism most readily observed from a single modality.

In practice, an attack may not leave a feature across all three modalities. For instance, a sensing spoofer using an RF repeater generates a false radar echo without a corresponding visual object, whereas a physical spoofing target (e.g., a drone or corner reflector) appears in both radar and camera observations. We formally capture this variation in the following definition.
\begin{definition}[Cross-modal presence]
\label{def:presentation}
Let $\mathcal{S}=\{\mathrm{c},\mathrm{s},\mathrm{i}\}$ denote the communication, sensing, and imaging modalities. The cross-modal presence of an attack is defined as the subset $\mathcal{P}\subseteq\mathcal{S}$ of modalities that capture observable features of the threat. For example, $\mathcal{P}=\varnothing$ indicates that no modality captures an observable signature, while $\mathcal{P}=\{\mathrm{s},\mathrm{i}\}$ indicates an attack observable only by radar and camera.
\end{definition}
Naturally, a detector relying solely on modality $m$ cannot observe the attack signature when $m \notin \mathcal{P}$. We thus consider physically feasible combinations for each attack class. The agent infers the inconsistencies from the measurements, without being given $\mathcal{P}$ or the parameters used to generate the attack.

\begin{figure*}[!t]
    \centering
    \includegraphics[width=0.95\textwidth]{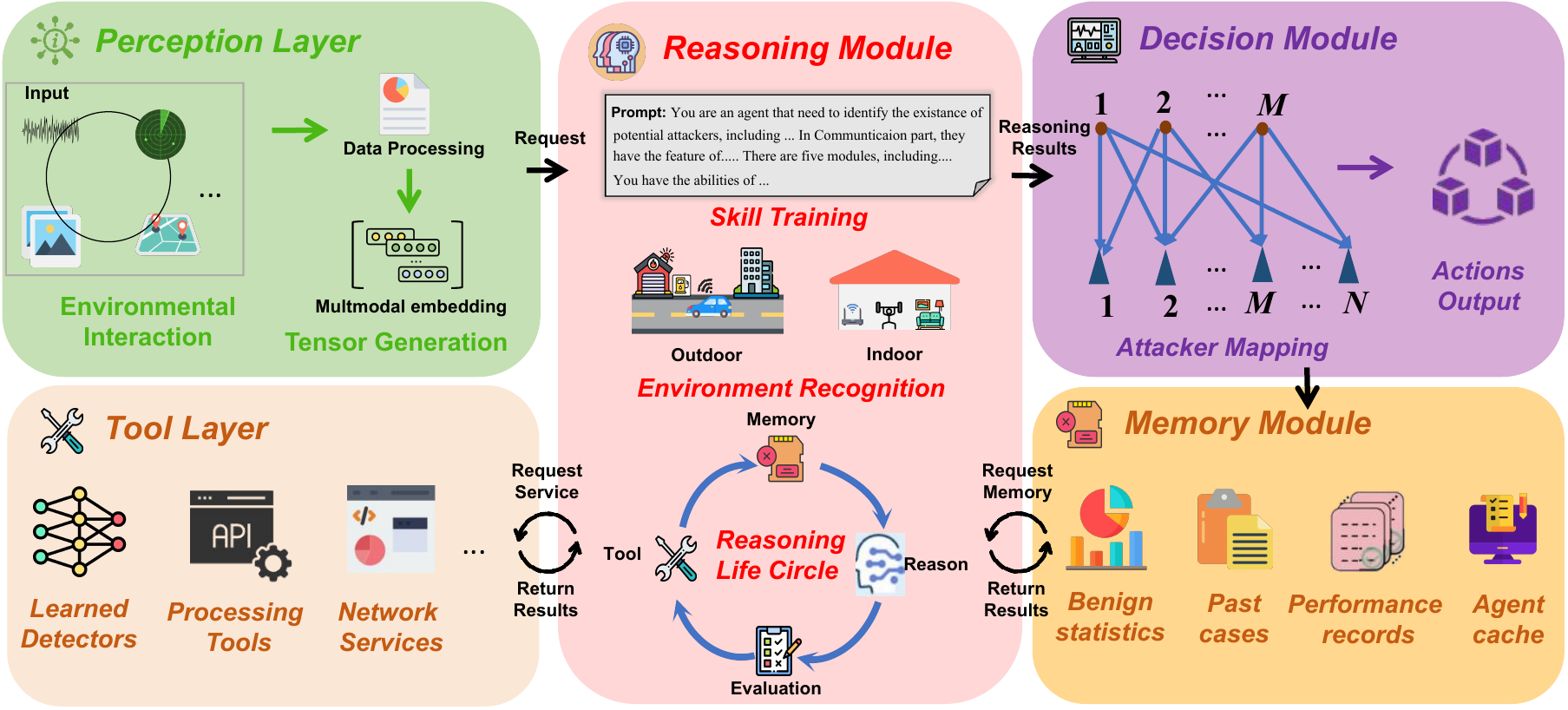}
    \caption{Overview of the proposed multimodal agentic AI framework for attack identification in ISAC systems.}
    \label{fig:framework}
\end{figure*}

\section{Proposed Agentic Framework}
\label{sec:framework}

\subsection{Overview}
\label{subsec:overview}

Fig.~\ref{fig:framework} shows the proposed framework. It consists of five modules, including perception, memory, reasoning, tool, and decision.

\begin{itemize}
\item The perception module extracts communication, radar, and camera data from the current data frame, processes each modality, and aligns the results into a single tensor representation on a common physical grid. It does not classify the attack.
\item The tool module provides various tools that the agent may call. These tools evaluate mathematical formulas, retrieve similar cases, and simulate the received waveforms under different physical conditions.
\item The memory module stores the statistics of the physical measurements, past cases and their labels, and the formulas and retrieval settings selected for each attack class. It also records the counterexamples encountered during validation.
\item The reasoning module employs an LLM agent to construct identification formulas and select the measurements used to compare cases. Upon detecting a distribution shift, the agent examines the unlabeled observations, calls the simulation tool to test competing explanations, and determines which formulas to retain, revise, or discard.
\item The decision module converts the resulting scores into attack labels. It applies per-class thresholds selected on a held-out source calibration split. The module returns a label set that may contain several concurrent attacks.
\end{itemize}
In the following, we detail the content of each module.
\subsection{Perception Module}
\label{subsec:perception}

The perception module converts multimodal communication, radar, and camera data into a unified tensor feature representation for subsequent processing. This module includes data extraction, modality processing, and tensor generation.

\subsubsection{Data Extraction}
Each multimodal data frame provides three observations. The communication chain supplies the uplink array samples $\mathbf{y}_{\mathrm{c}}$ in \eqref{eq:comm_rx}. From these samples, the module extracts a pilot-domain least-squares channel estimate, the sample covariance of the array, and carrier frequency offset. The sensing chain supplies the radar returns $\mathbf{y}_{\mathrm{s}}$ in \eqref{eq:radar_rx}. From these returns, the module extracts a range--Doppler--azimuth cube and a list of constant-false-alarm-rate (CFAR) detections. The camera supplies the detections $\mathcal{D}=\{(\theta_j,\varrho_j,\upsilon_j)\}$ of bearing, range, and object class.

\subsubsection{Modality Processing}
The three streams are processed into the spatial maps that enter the tensor.
The communication receiver applies a matched filter to the channel estimate to form a delay--azimuth power map. A Capon azimuth spectrum obtained from the array covariance is broadcast along the range dimension.
Radar processing collapses the range--Doppler--azimuth cube onto four azimuth--range maps, including echo power, the dominant radial velocity, a CFAR detection mask, and amplitude stability over the coherent processing interval.
Camera processing places each detection as a Gaussian blob on the same azimuth--range plane, widens the blob to the array beamwidth, and forms an occupancy map and a large-object indicator.

\subsubsection{Tensor Generation}
The perception module then builds a single tensor by placing the three processed maps onto a shared azimuth--range raster. This alignment allows the receiver to check whether peaks in different modalities agree as the user and reflectors move. Radar delay is converted to two-way range $c\tau/2$, where $c$ is the speed of light. Camera detections already carry line-of-sight range. Communication delay is converted to the one-way path length $c\tau$, and this branch is aligned on azimuth when it is compared with the other two. Each map is interpolated onto the common bins, and a cell that a modality did not observe is set to zero. Power maps are compressed relative to their own maxima and mapped onto $[0,1]$, so the grid stores the spatial pattern as the received power varies. The scalar measurements retain the absolute power levels. The two communication maps, four radar maps, and two camera maps are then stacked as the first eight channels of $\mathbf{G}\in\mathbb{R}^{C\times A\times R}$.

The remaining three channels are residuals, which measure how much of what one modality reports cannot be explained by the others. Let $\rho_i^m$ denote the relative power or detection confidence of observation $i$ in modality $m$, and let $s_{ij}^m$ denote the largest Gaussian association score with a candidate from supporting source $j$. The score is zero if there is no candidate. For a set of supporting sources $\mathcal{J}_m$, the residual amplitude is
\begin{equation}
    \zeta_i^m=\rho_i^m\prod_{j\in\mathcal{J}_m}(1-s_{ij}^m), \qquad m\in\mathcal{S}.
    \label{eq:residual}
\end{equation}
Radar and camera detections are associated by azimuth and range, accounting for the uncertainty of both measurements. A radar echo can also be supported by the registered user. Communication peaks are compared with the registered user and the observed objects by azimuth alone. Each residual is placed on the corresponding grid. A large $\zeta_i^{\mathrm{s}}$ indicates an echo with little support from the camera or the registered user, a large $\zeta_i^{\mathrm{c}}$ an unexplained communication peak, and a large $\zeta_i^{\mathrm{i}}$ a visible object with little radar support.

The perception output consists of the aligned tensor $\mathbf{G}$ and the scalar vector $\boldsymbol{\varphi}$.

\subsection{Tool Module}
\label{subsec:tool}

The tool module evaluates the formulas specified by the agent, retrieves historical cases, and simulates waveforms to test physical hypotheses. The CNNs serve as independent benchmarks. The agent receives neither their predictions nor their embeddings.

\subsubsection{Physical Measurements}
Each observation $\mathbf{x}$ contains 105 features, including scalar measurements from $\boldsymbol{\varphi}$ and spatial summaries of $\mathbf{G}$. For example, the agent can compare a narrowband peak with the power in the remaining subcarriers or examine the radar energy outside the camera support. The agent specifies a formula using measurement indices, arithmetic, ranks, and a restricted set of scalar functions. The executor rejects unknown variables and operations. To compare quantities on different scales, we define the empirical rank of $u$ in a reference set $D$ as
\begin{equation}
 H_D(u)=\frac{1}{|D|}\sum_{v\in D}\left(\mathbb{1}\{v<u\}
                  +\tfrac{1}{2}\mathbb{1}\{v=u\}\right).
 \label{eq:rank}
\end{equation}
This convention assigns equal values the same rank. All reference sets are fixed before testing.

\subsubsection{Waveform Simulation}
A high value of a formula may have several physical explanations. A narrowband component, for instance, may arise from leakage from a receiver oscillator or from a neighboring transmitter. To distinguish these explanations, the agent specifies an intervention for the mechanism of interest, a competing mechanism, a benign change, a propagation setting, and a minimum response margin. The simulator holds the underlying scene, transmitted symbols, and noise realization fixed across the corresponding observations. A change in transmitter power or camera alignment is rendered again with the same random seed. Other interventions change the received signals before the receiver computes the features.

The simulator provides two variants per attack class. These cover oscillator leakage and reflections from a silent device, partial- and full-band interference, displaced pilots with different oscillator and in-phase/quadrature errors, and false echoes of different strengths. Benign controls include neighboring OFDM traffic, a $10$~dB reduction in user transmit power, and a $6^\circ$ camera alignment error. The simulator caches the observations for each combination of intervention and background. Thus, two formulas evaluated on the same case see exactly the same measurements.

\subsection{Memory Module}
\label{subsec:memory}

The agent stores labeled source cases, the physical measurements used by each class, and the formulas and retrieval settings that passed source validation. For a class $k$, let $\mathcal{N}_k(\mathbf{x})$ denote the retrieved source cases. A retrieval setting assigns a nonnegative similarity weight $a_{ki}$ to case $i$. Its score is
\begin{equation}
 r_k(\mathbf{x})=\frac{\sum_{i\in\mathcal{N}_k(\mathbf{x})}a_{ki} b_{k,i}}
                       {\sum_{i\in\mathcal{N}_k(\mathbf{x})}a_{ki}} .
 \label{eq:case}
\end{equation}
The distance, feature weights, neighborhood size, and weighting kernel can differ across classes. The agent also records the experimental conditions, the most difficult counterexample, and the decision to retain, revise, or reject each candidate. The target observations provide distributional information only. They never enter the labeled case memory.

\subsection{Reasoning Module}
\label{subsec:reasoning}

\subsubsection{Knowledge Acquisition}
We divide the labeled source training set by recording time, using approximately three quarters of the frames for discovery and the remainder for validation. The prompt provides physical descriptions of the six attack mechanisms and statistics from the labeled discovery cases. For each attack, it asks the LLM to select five physical measurements, propose two formulas, and specify how to measure the similarity between cases. The agent performs this task in two rounds. During discovery, retrieval excludes cases from the query's recording time. The agent uses the missed attacks and false alarms from the first round to revise the features and distances in the second round.

For each round, the executor compares retrieval using the five measurements alone with retrieval after adding either or both formulas. The validation criterion is average precision minus the Brier score. Retaining a formula requires a validation gain above $0.002$, a discovery gain of at least $-0.02$, and a sum of the two gains above $0.004$. The joint choice must pass the same tests against the better individual formula, and both formulas must also pass separately. In a third round, the LLM selects the formulas and sets the weights for the two retrieval strategies, referred to as views. An inadmissible choice leaves that view with the raw measurements only. The LLM parameters remain fixed.

For example, in one trial with 40 labeled outdoor frames, GPT-6.3 Astra proposed a feature for communication jamming given by
\begin{equation*}
 f_{\mathrm{jam}}(\mathbf{x}) =
 H(P_{\perp})\big[1-H(C_{\mathrm{cp}})\big]\big[1-H(F_{\mathrm{s}})\big],
\end{equation*}
where $C_{\mathrm{cp}}$ and $F_{\mathrm{s}}$ denote the cyclic prefix correlation and spectral flatness, respectively. To obtain $P_{\perp}$, the receiver projects the uplink signal onto the subspace orthogonal to the registered user's steering vector and measures the residual power relative to the noise floor. For each measurement, $H$ denotes its empirical rank among the source training values as in \eqref{eq:rank}. A partial-band jammer can increase $P_{\perp}$ while reducing both $C_{\mathrm{cp}}$ and $F_{\mathrm{s}}$. The feature thus takes a large value when all three changes occur together. After validation, the agent retained $f_{\mathrm{jam}}$ as a sixth coordinate for case retrieval in the first view.

Let $r_{kv}$ be the mean retrieval score over the retained distance settings of round $v$. With normalized round weights $\alpha_{kv}$ and a class-specific suppression exponent $\gamma_k$, the source score is
\begin{align}
 u_k &= \sum_{v=1}^{2}\alpha_{kv} r_{kv}, \qquad
       \sum_{v=1}^{2}\alpha_{kv}=1, \nonumber\\
 s_k &= u_k\left(1-\max_{\ell\ne k}u_\ell\right)^{\gamma_k}.
 \label{eq:source}
\end{align}
The suppression term lowers the score of class $k$ when a competing class has a high retrieval score. Several scores can still exceed their respective thresholds. Within the same deployment, we keep the formulas and retrieval settings fixed. The cases selected by \eqref{eq:case} can change from frame to frame as the channel varies.

\subsubsection{Environment Recognition}
For transfer to another deployment, the receiver collects a window $\mathcal{W}$ of $n$ unlabeled observations, which may include attacks. The agent compares the window with the source measurements without using a scenario identifier. It flags a shift when at least $10\%$ of measurements have a Kolmogorov--Smirnov distance from the source distribution exceeding $\max\{0.20,1.36\sqrt{1/n+1/N}\}$, where $N$ is the source training size.

Upon detecting a shift, the agent selects representative quantiles of noise and signal levels, delay and angular spread, and other physical measurements. The executor adjusts the agent's confidence in each estimate using the sample count and the difference between the medians of odd- and even-indexed samples. For each source view, the agent can retain the original scale, align measurement percentiles, remove derived terms after alignment, or suspend the view. It retains at least one view for each class. The agent also chooses three measurements, a distance metric, and a neighborhood size for an additional search of the source memory. We combine $70\%$ of each retained view's score with $30\%$ of the additional retrieval score before applying \eqref{eq:source}. We denote the resulting score by $s_k^{\mathrm{old}}$.

\subsubsection{Counterfactual Validation}
After a change in deployment, the prompt asks the agent to test its formulas in simulated physical experiments and revise them when it finds counterexamples. The agent proposes one indicator per class in each of two rounds. In the second round, it uses the first indicator's source discrimination and stability across the unlabeled window to revise the formula and retrieval settings. It then designs a separate waveform experiment for each indicator $f$. The simulator returns a reference observation $\mathbf{x}_0$ and three matched outcomes $\mathbf{x}_k$, $\mathbf{x}_j$, and $\mathbf{x}_b$ for the selected mechanism, a rival class $j$, and the benign control. We map the simulated measurements to source units using a common percentile map estimated on the simulation discovery partition. Let $D_f$ denote the source values of $f$. The signed responses and the margin are
\begin{align}
 d_t &= H_{D_f}(f(\mathbf{x}_t))-H_{D_f}(f(\mathbf{x}_0)),
 \quad t\in\{k,j,b\},\nonumber\\
 g &= d_k-\max\{0,d_j,d_b\}.
 \label{eq:margin}
\end{align}
The indicator passes a matched trial if $g$ reaches the agent's prespecified margin $\eta\in[0.01,0.10]$. A large response to both an attack and a benign change can therefore fail the trial.

The agent inspects the lowest-margin case in its selected setting and the changes in individual measurements. It chooses a parent formula and proposes a revision under the same interventions and margin. Support is the mean of the pass fractions in the selected setting and across all settings. We assess each formula by $2\,\mathrm{AUC}-1$ on each source partition, where AUC is the area under the receiver operating characteristic curve. The merit score combines these values with the directional response to a change in one measurement and penalizes instability, residual shift, and redundancy. When the parent passes the source checks with positive merit, a revision must improve discovery support without reducing either its source validation score or its merit by more than $0.08$. The executor selects the parent or the revision before testing both on independent simulation backgrounds. The LLM never observes these confirmation results when proposing the revision.

\subsubsection{Result Evaluation}
On both partitions the selected setting must reach the required mean margin, the overall mean margin must be positive, support must be at least $0.5$, and at most a quarter of the backgrounds may exhibit $d_k<-\eta$. A candidate must also pass source discrimination, redundancy, and unlabeled stability checks. A failed check or an abstention sets the formula weight $w_k$ to zero. Otherwise, the weight increases with the weaker of the two support values, the reliability of the environmental estimates, the merit score, and the agent's confidence. The factor $\sqrt{n/(n+20)}$ limits the influence of short windows. We cap $w_k$ at $0.4$.

\begin{algorithm}[!t]
\footnotesize
\DontPrintSemicolon
\LinesNumbered
\caption{Attack identification across deployments}
\label{alg:reasoning}
\KwIn{Source knowledge, calibration scores and thresholds, unlabeled window $\mathcal{W}$, and a query frame}
\KwOut{Set of detected attack classes $\hat{\mathcal{A}}$}
Check for a distribution shift when $\mathcal{W}$ is nonempty\;
\If{$\mathcal{W}$ is empty or no shift is detected}{
  Apply the source score in \eqref{eq:source} and the source thresholds\;
  \KwRet{$\hat{\mathcal{A}}$}\;
}
Estimate the changes in the physical measurements\;
\ForEach{attack class $k$}{
  Propose an indicator and a retrieval strategy\;
  Use source and window checks to revise both\;
  \ForEach{indicator $f\in\{f_{k,1},f_{k,2}\}$}{
    Choose an intervention, a rival, a control, a setting, and a margin\;
    Measure the paired responses in \eqref{eq:margin}\;
  }
  Inspect counterexamples and revise the selected parent\;
  Retest the revision under the same conditions\;
  Select one version using discovery and source checks\;
  Test both versions on independent simulation backgrounds\;
  Weight the selected formula, setting $w_k=0$ if rejected\;
}
Freeze the updated knowledge for the observation window\;
Compute the query scores using \eqref{eq:transfer} and apply \eqref{eq:decision}\;
\KwRet{$\hat{\mathcal{A}}$}\;
\end{algorithm}

\subsection{Decision Module}
\label{subsec:decision}

For each class let $H_{\mathcal{W},s}$ and $H_{\mathcal{W},f}$ denote the ranks of the old score and accepted formula with respect to their values on $\mathcal{W}$. The new formula uses the aligned observation $T_{\mathcal W}(\mathbf{x})$. Each nonconstant measurement is mapped from its rank in the unlabeled window to the corresponding source quantile. A field that is constant in either reference retains its original value. The updated score is
\begin{align}
 z_k &= (1-w_k)H_{\mathcal{W},s}(s_k^{\mathrm{old}})
         + w_k H_{\mathcal{W},f}(f_k(T_{\mathcal W}(\mathbf{x}))),\nonumber\\
 \hat p_k &= Q_{\mathcal{C},k}\big(H_{\mathcal{W},z}(z_k)\big),
 \label{eq:transfer}
\end{align}
where $Q_{\mathcal{C},k}$ is the quantile function of the frozen source calibration scores. The executor omits the formula term when $w_k=0$. With no observations or no detected shift, the receiver uses $\hat p_k=s_k$. The source calibration negatives determine a class-specific threshold $\vartheta_k(\epsilon)$ for false-alarm budget $\epsilon$. The final decision is
\begin{equation}
    \hat b_k = \mathbb{1}\{\hat p_k \ge \vartheta_k(\epsilon)\},\qquad
    \hat{\mathcal{A}} = \{k : \hat b_k = 1\}.
    \label{eq:decision}
\end{equation}
The set $\hat{\mathcal{A}}$ allows several attacks to be reported together. The same source false-alarm budget is used for every baseline. Within a deployment, the receiver applies the source thresholds to the scores in \eqref{eq:source} at each recording time. After transfer, Algorithm~\ref{alg:reasoning} updates the knowledge once per shifted window. The receiver then scores each frame locally with the same thresholds. The target false-alarm rates may differ from the source rates.
\section{Performance Evaluation}
\label{sec:evaluation}

In this section, we evaluate the proposed framework in outdoor vehicular and indoor pedestrian scenarios. We first introduce the evaluation setup and then answer the following research questions.
\begin{itemize}
    \item \textbf{RQ1.} How does training set size affect identification at other recording times in the same deployment?
    \item \textbf{RQ2.} How does the proposed framework perform under different LLMs?
    \item \textbf{RQ3.} How does the proposed framework compare with existing methods as channel conditions vary within a deployment?
    \item \textbf{RQ4.} How much does identification degrade after direct transfer, and how well can the agent adapt without target labels or retraining?
    \item \textbf{RQ5.} How do the physical features and case similarity measures selected by the LLM affect identification with few labeled frames?
\end{itemize}

\begin{figure}[!t]
    \centering
    \includegraphics[width=0.8\linewidth]{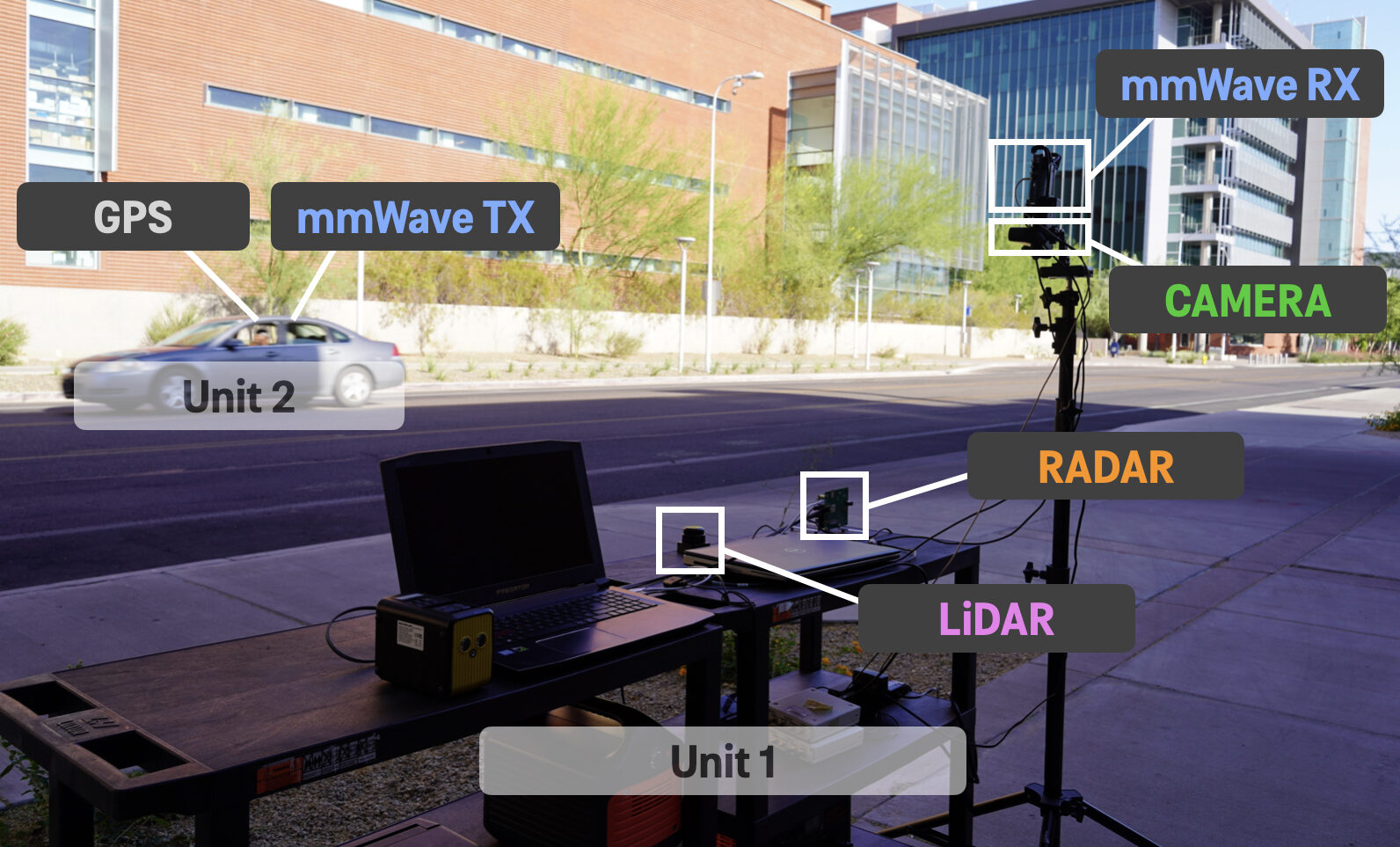}\\[-0.15em]
    {\footnotesize (a) Outdoor vehicular environment (Scenario~31).}\\[0.55em]
    \includegraphics[width=0.8\linewidth]{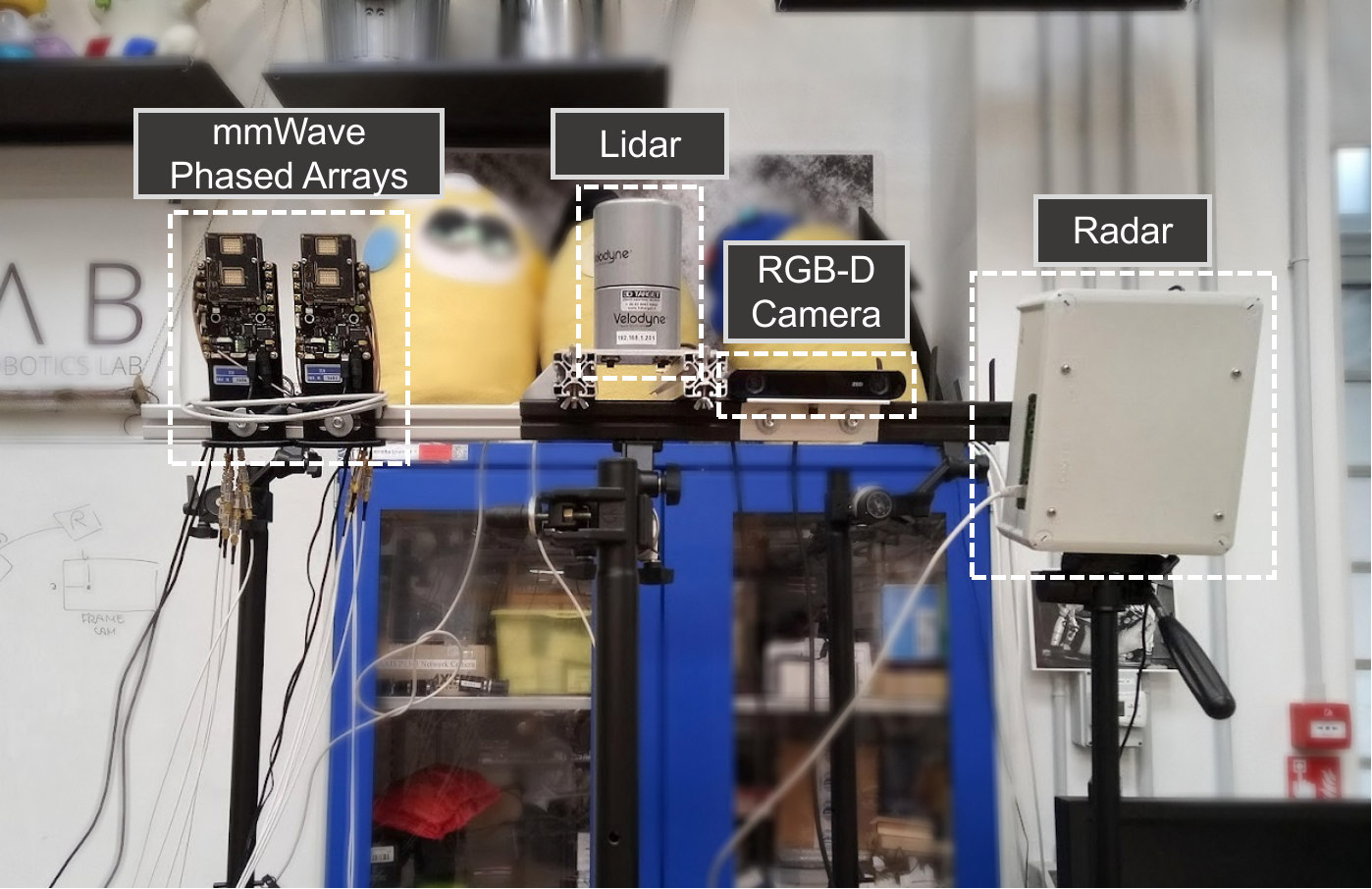}\\[-0.15em]
    {\footnotesize (b) Indoor pedestrian environment (Scenario~42).}
    \caption{Recording geometries of the two DeepSense~6G deployments \cite{ref:deepsense}. The images are selected from the DeepSense 6G website and reproduced with permission from the DeepSense 6G team.}
    \label{fig:scenarios}
\end{figure}

\subsection{Simulation Setup and Dataset}

The simulated system follows Section~\ref{sec:threat}. A monostatic ISAC BS equipped with a uniform linear array of $M=16$ elements spaced $\lambda/2$ apart serves one registered single-antenna user while sensing the surrounding scenario. A co-located camera provides the third observation modality. The BS transmits at $30$~dBm over a bandwidth of $B=200$~MHz at $28$~GHz, and the receiver noise figure is $7$~dB. Of the $N_c=256$ OFDM subcarriers, 128 are allocated to communication and 128 to sensing. We use $N_s=64$ slow-time symbols with a spacing of $\varsigma=32$ symbol durations and a cyclic-prefix ratio of $\kappa=0.25$.

We use measurements from two DeepSense~6G scenarios \cite{ref:deepsense}. Scenario~31 is an outdoor vehicular deployment with a roadside receiver and targets at ranges of approximately $8$ to $95$~m, whereas Scenario~42 is an indoor pedestrian deployment with targets at approximately $1.5$ to $28$~m. Fig.~\ref{fig:scenarios} shows the two recording geometries. The recordings provide the scene geometry \cite{9771835}, imagery \cite{9512383}, and FMCW radar observations \cite{9771564}. We synthesize the OFDM-ISAC waveforms, the corresponding radar returns, and the six attacks of Section~\ref{subsec:adversary} for these scenes. Each simulated frame is benign or contains one attack.

Several frames may share a DeepSense recording time. We therefore keep recording times disjoint across training, calibration, and testing. The outdoor and indoor calibration sets contain 314 and 92 frames, respectively. We evaluate individual snapshots from 553 outdoor and 111 indoor recording times, giving 581 and 155 test frames. The agent has no access to the scenario index, attack parameters, or ground-truth configuration.

We characterize channel variations within each deployment by the uplink signal-to-noise ratio (SNR). On a given subcarrier, we divide the sum of the registered user's received path powers per antenna element by the thermal noise power. This nominal SNR ranges from $-16.4$ to $24.6$~dB outdoors and from $14.7$ to $37.3$~dB indoors. We use it only to group test frames after identification.

Within each deployment we draw nested sets of 40, 200, and 400 labeled training frames in proportion to the source label patterns. All methods use the same indices for each seed (20260830, 20260831, and 20260832). Calibration and test sets remain fixed across sizes and seeds. We exclude calibration frames from the training count. For adaptation, the agent draws unlabeled observations from distinct recording times in the target training pool. The same target test set is reserved for scoring all methods.

\subsection{Baselines}

We retain the single-modality baselines to determine which attacks are identifiable from each sensor. We also evaluate multimodal rules and a multimodal CNN to compare the agent with methods that have access to the same sensing modalities.

\begin{itemize}
\item \textbf{Physical rules.} Rules-C and Rules-R retain the communication or radar measurements, respectively, and mask the other inputs. Rules uses all modalities. The rule scores average soft activations of physical consistency tests \cite{ref:rule_consistency}. The reference quantiles are obtained from the source training observations. The rules and thresholds remain fixed after transfer.
\item \textbf{Convolutional detectors.} CNN-C, CNN-R, and CNN-Cam use only communication, radar, and camera inputs, respectively \cite{ref:jamming_dl,ref:cnn_gnss_jam}. CNN uses the complete grid and scalar vector. The networks are trained on the source data for 40 epochs using AdamW, a batch size of 32, an initial learning rate of $2\times10^{-3}$, and weight decay of $10^{-4}$. For direct transfer, we retain the source weights and thresholds without correcting the inputs or output scores.
\item \textbf{Proposed scheme.} We use Qwen4-Max and GPT-6.3 Astra, abbreviated as Qwen and Astra, throughout the experiments. For the comparison under different LLMs, we further evaluate DeepSeek-V4-Pro and Grok 4.7. We query each model through its provider's API. Qwen and DeepSeek operate with thinking disabled, while Astra and Grok use low reasoning effort. Each agent independently generates the formulas and selects the case retrieval settings using the same physical knowledge and source observations. None of the agents receives the CNN predictions.
\end{itemize}

\begin{table}[!t]
\centering
\renewcommand\arraystretch{1.15}
\caption{\upshape Average $F_1$ within each deployment versus the number of labeled training frames, in percent.}
\label{tab:size}
\small
\setlength{\tabcolsep}{4.0pt}
\begin{tabular}{lccccc}
\toprule
\textbf{Env.} & \textbf{Frames} & \textbf{Rules} & \textbf{CNN} & \textbf{Qwen} & \textbf{Astra} \\
\midrule
\multirow{3}{*}{Outdoor} & 40 & 41.3 & 35.4 & 51.7 & \best{53.8} \\
 & 200 & 41.1 & 53.9 & 57.7 & \best{59.3} \\
 & 400 & 41.0 & 57.9 & \best{60.2} & 59.8 \\
\midrule
\multirow{3}{*}{Indoor} & 40 & 30.5 & 41.6 & \best{46.4} & 44.2 \\
 & 200 & 29.7 & 50.2 & \best{51.4} & 49.8 \\
 & 400 & 29.3 & 50.7 & 49.9 & \best{51.7} \\
\bottomrule
\end{tabular}
\end{table}

\begin{table*}[!b]
\centering
\renewcommand\arraystretch{1.2}
\caption{\upshape Per-class detection with four LLM agents at a source false-alarm budget of $0.1$, in percent.}
\label{tab:llm}
\resizebox{0.98\textwidth}{!}{%
\begin{tabular}{clcccccccccccc}
\toprule
\multirow{2}{*}{\textbf{Env.}} & \multirow{2}{*}{\textbf{Attack class}} & \multicolumn{3}{c}{\textbf{Qwen4-Max}} & \multicolumn{3}{c}{\textbf{DeepSeek-V4-Pro}} & \multicolumn{3}{c}{\textbf{Grok 4.7}} & \multicolumn{3}{c}{\textbf{GPT-6.3 Astra}} \\
\cmidrule(lr){3-5} \cmidrule(lr){6-8} \cmidrule(lr){9-11} \cmidrule(lr){12-14}
 & & Rec. & Prec. & $F_1$ & Rec. & Prec. & $F_1$ & Rec. & Prec. & $F_1$ & Rec. & Prec. & $F_1$ \\
\midrule
\multirow{7}{*}{\shortstack[c]{Vehicular\\Outdoor\\Environment}} & Comm. eavesdropping risk & 61.1 & 49.7 & 54.8 & 57.6 & 44.8 & 50.0 & 56.6 & 47.4 & 51.4 & \best{63.6} & \best{50.2} & \best{56.1} \\
 & Sensing eavesdropping risk & \best{19.0} & \best{22.1} & \best{20.4} & 13.8 & 15.1 & 14.4 & 9.5 & 12.8 & 10.9 & 15.3 & 19.1 & 16.7 \\
 & Comm. jamming & 94.9 & 59.5 & 73.1 & 93.1 & 58.0 & 71.4 & 93.5 & \best{61.6} & \best{74.3} & \best{95.4} & 58.6 & 72.6 \\
 & Sensing jamming & 96.6 & \best{57.6} & \best{72.2} & 96.6 & 57.5 & 72.0 & 96.6 & 56.1 & 71.0 & \best{98.0} & 55.0 & 70.4 \\
 & Comm. spoofing & \best{83.3} & 56.3 & 67.2 & 82.9 & 50.6 & 62.7 & 71.9 & 44.7 & 55.0 & 82.9 & \best{61.6} & \best{70.6} \\
 & Sensing spoofing & 81.1 & \best{67.2} & \best{73.5} & 78.4 & 63.5 & 70.2 & 81.1 & 58.8 & 68.0 & \best{81.5} & 64.8 & 72.2 \\
\cmidrule(lr){2-14}
 & \textit{Average} & 72.7 & \best{52.1} & \best{60.2} & 70.4 & 48.3 & 56.8 & 68.2 & 46.9 & 55.1 & \best{72.8} & 51.5 & 59.8 \\
\midrule
\multirow{7}{*}{\shortstack[c]{Indoor\\Environment}} & Comm. eavesdropping risk & 12.6 & 33.2 & 17.6 & \best{16.1} & 28.1 & \best{20.4} & 10.3 & 11.2 & 10.8 & 13.8 & \best{37.0} & 19.2 \\
 & Sensing eavesdropping risk & 15.8 & 21.2 & 17.7 & 14.0 & 20.3 & 16.3 & 7.0 & 10.7 & 8.5 & \best{22.8} & \best{24.2} & \best{23.4} \\
 & Comm. jamming & 78.6 & \best{35.9} & 48.6 & 83.3 & 32.2 & 46.4 & \best{95.2} & 34.5 & \best{50.3} & 85.7 & 34.6 & 49.2 \\
 & Sensing jamming & \best{100.0} & \best{48.5} & \best{65.3} & 93.3 & 41.2 & 57.1 & 95.6 & 44.7 & 60.8 & \best{100.0} & 47.5 & 64.4 \\
 & Comm. spoofing & \best{100.0} & 64.6 & 78.2 & \best{100.0} & \best{71.5} & \best{83.0} & \best{100.0} & 64.8 & 78.6 & \best{100.0} & 64.1 & 77.7 \\
 & Sensing spoofing & 85.3 & 62.5 & 71.7 & \best{88.0} & 62.3 & 72.7 & 84.0 & 64.9 & 72.7 & 85.3 & \best{69.4} & \best{76.1} \\
\cmidrule(lr){2-14}
 & \textit{Average} & 65.4 & 44.3 & 49.9 & 65.8 & 42.6 & 49.3 & 65.4 & 38.5 & 46.9 & \best{67.9} & \best{46.1} & \best{51.7} \\
\bottomrule
\end{tabular}}
\end{table*}

\subsection{Evaluation Metrics}

In this work, recall, precision, and $F_1$ score are chosen to evaluate the accuracy of attack identification. For any attack class $k$, the test-set counts for true positives (TP), false positives (FP), and false negatives (FN) are first computed as
\begin{subequations}
\label{eq:metric_counts}
\begin{align}
    \mathrm{TP}_k &= \sum_{i\in\mathcal{T}} b_{k,i}\hat b_{k,i}, \\
    \mathrm{FP}_k &= \sum_{i\in\mathcal{T}} (1-b_{k,i})\hat b_{k,i}, \\
    \mathrm{FN}_k &= \sum_{i\in\mathcal{T}} b_{k,i}(1-\hat b_{k,i}),
\end{align}
\end{subequations}
where $\mathcal{T}$ is the test set, and $b_{k,i}, \hat b_{k,i} \in \{0, 1\}$ represent the ground-truth and predicted indicators, respectively. Recall, precision, and $F_1$ are defined as
\begin{align}
 R_k &= \frac{\mathrm{TP}_k}{\mathrm{TP}_k+\mathrm{FN}_k},\label{eq:recall}\\
 P_k &= \frac{\mathrm{TP}_k}{\mathrm{TP}_k+\mathrm{FP}_k},\label{eq:precision}\\
 F_{1,k} &= \frac{2\mathrm{TP}_k}{2\mathrm{TP}_k+\mathrm{FP}_k+\mathrm{FN}_k}.
 \label{eq:f1}
\end{align}
We assign zero to a metric with a zero denominator. For each seed, we compute the macro-averages $\bar R=K^{-1}\sum_{k}R_k$, $\bar P=K^{-1}\sum_{k}P_k$, and $\bar F_1=K^{-1}\sum_{k}F_{1,k}$. We then average over the three seeds. Every method uses its own source calibration negatives to set the same per-class false-alarm budget of $0.1$. The $95\%$ intervals use 4,000 paired bootstrap samples of the original test recording times. All frames derived from a given time are resampled together, with the same draws across methods, seeds, and observation windows. The intervals condition on the fitted source models and the two deployments.

\subsection{Impact of the Training Set Size}
\label{subsec:size}

Table~\ref{tab:size} reports the average $F_1$ score on frames from other recording times in the same deployment. Each detector operates with its training and calibration settings fixed. Both agents achieve their largest gains over the multimodal CNN with only 40 outdoor frames. At this training size, Astra and Qwen achieve average $F_1$ scores of $53.8\%$ and $51.7\%$, respectively, compared with $35.4\%$ for the CNN and $41.3\%$ for the physical rules. The gains over the CNN are 18.4 and 16.3 percentage points, with paired $95\%$ confidence intervals of $[15.6,21.2]$ and $[13.7,19.0]$ points, respectively. With 40 indoor frames, the gains are smaller at 2.7 points for Astra ($[-2.1,7.5]$) and 4.8 points for Qwen ($[0.3,9.7]$). At 200 frames, the outdoor scores reach $59.3\%$ for Astra, $57.7\%$ for Qwen, and $53.9\%$ for the CNN. As the outdoor training set grows from 40 to 400 frames, the CNN gains 22.5 points in average $F_1$, compared with 5.9 points for Astra. At 400 frames, the confidence intervals for both agents' gains over the CNN include zero in both environments. We use 400 labeled source frames for RQ2--RQ4 and return to 40 frames for the ablation study in RQ5.

\subsection{Identification under Different LLMs}
\label{subsec:llm}

Table~\ref{tab:llm} compares the attack-identification performance of four LLMs under the same training and calibration protocol. Qwen achieves the highest outdoor average $F_1$ score of $60.2\%$, followed by Astra, DeepSeek, and Grok with $59.8\%$, $56.8\%$, and $55.1\%$, respectively. Indoors, Astra achieves the highest average of $51.7\%$, compared with $49.9\%$ for Qwen, $49.3\%$ for DeepSeek, and $46.9\%$ for Grok.

The four LLMs nevertheless exhibit different strengths across attack classes. Grok achieves the highest $F_1$ score for outdoor communication jamming at $74.3\%$, while Qwen performs best for outdoor sensing jamming and sensing spoofing. For indoor communication spoofing, all four agents achieve $100\%$ recall. DeepSeek attains the highest precision of $71.5\%$ and thus the highest $F_1$ score of $83.0\%$. For sensing eavesdropping risk, the highest $F_1$ scores are $20.4\%$ outdoors and $23.4\%$ indoors, achieved by Qwen and Astra, respectively.

As in Table~\ref{tab:size}, we use Qwen and Astra in both environments in the remaining experiments.

\begin{figure}[!b]
    \centering
    \includegraphics[width=0.9\linewidth]{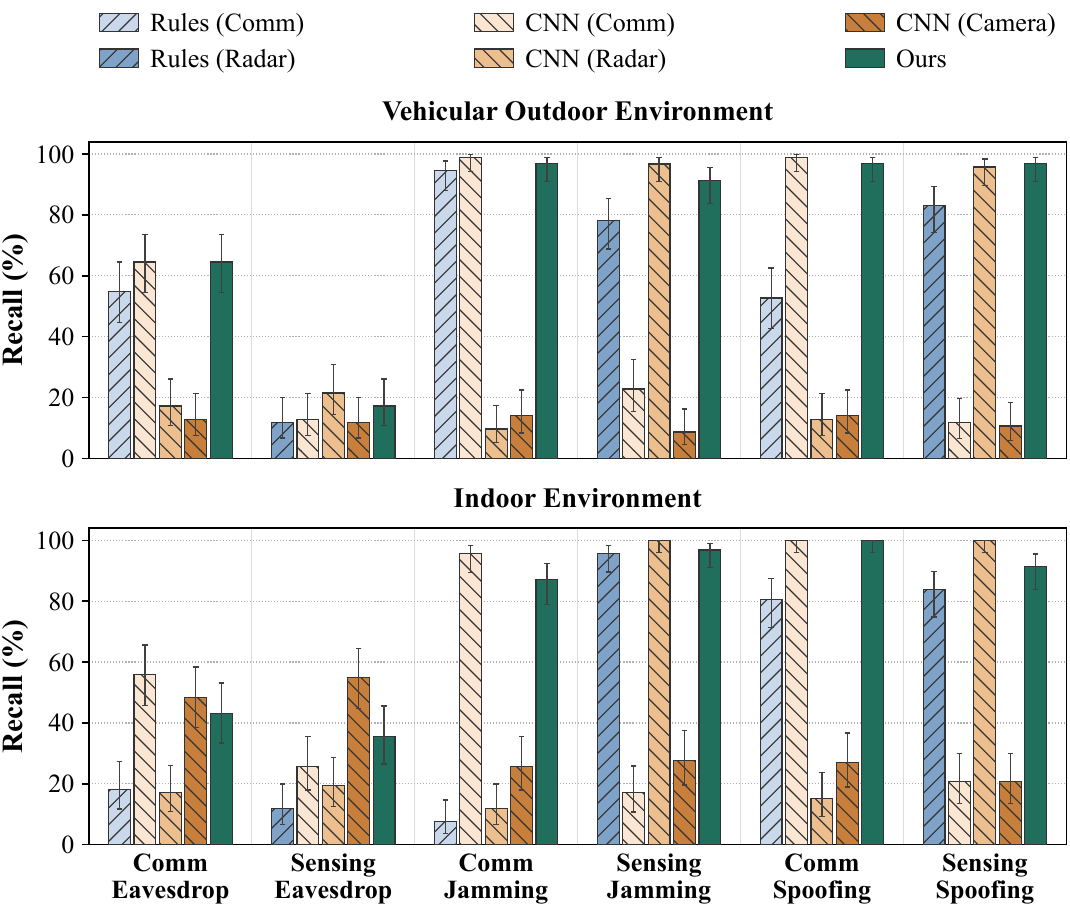}
    \caption{Recall of the four multimodal methods at a source false-alarm budget of $0.1$. Error bars indicate $95\%$ confidence intervals.}
    \label{fig:recall}
\end{figure}

\begin{figure}[!b]
    \centering
    \includegraphics[width=0.9\linewidth]{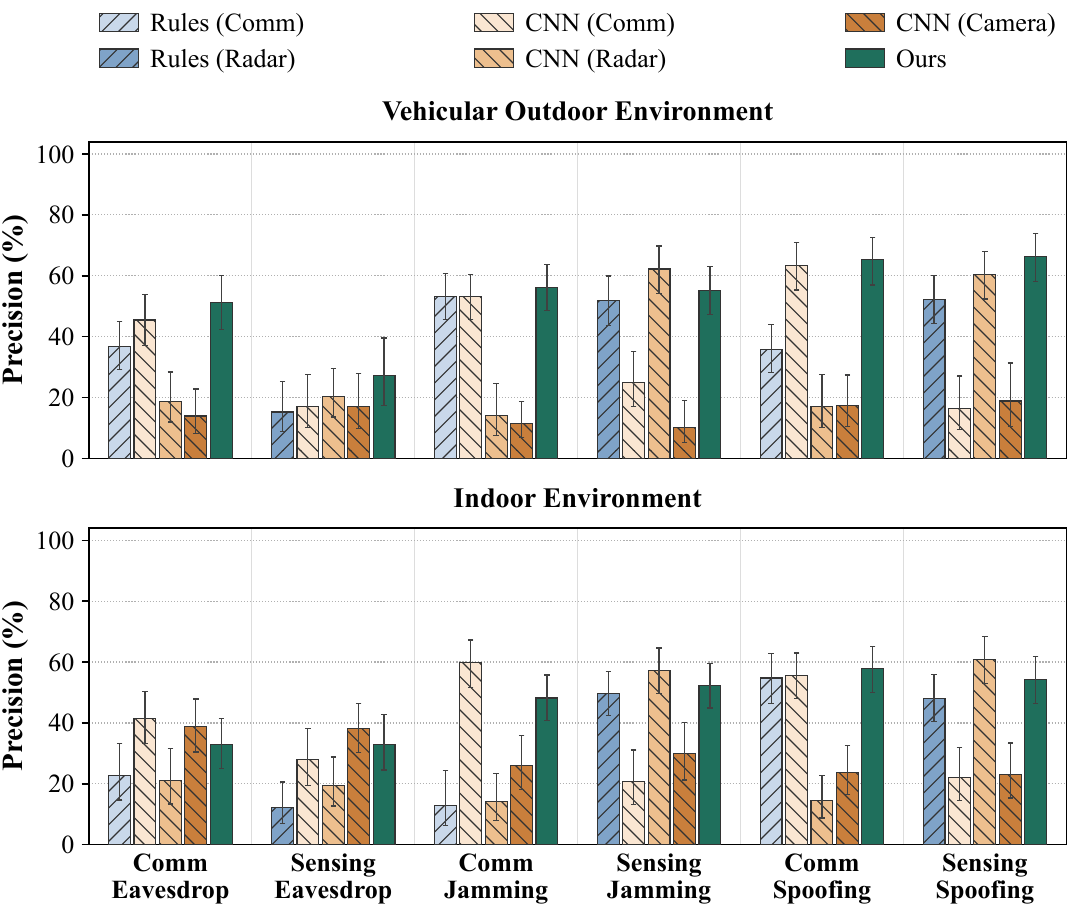}
    \caption{Precision of the four multimodal methods under the same calibration and resampling procedure as in Fig.~\ref{fig:recall}.}
    \label{fig:precision}
\end{figure}

\subsection{Identification Within Each Deployment}
\label{subsec:comparison}

\subsubsection{Recall Performance}
Fig.~\ref{fig:recall} compares the per-attacker recall in the outdoor and indoor scenarios. In the outdoor environment, Astra identifies $95.4\%$ of communication jamming cases and $98.0\%$ of sensing jamming cases. The multimodal CNN identifies $86.6\%$ and $83.8\%$, respectively. For sensing eavesdropping risk outdoors, the CNN achieves $24.9\%$ recall, ahead of Qwen at $19.0\%$ and Astra at $15.3\%$.

Averaged over the six classes, the outdoor recall of Astra is $72.8\%$, compared with $69.6\%$ for the multimodal CNN. Indoors, the corresponding rates are $67.9\%$ and $67.6\%$. Although both agents identify all indoor communication spoofing cases, their recall is lower for communication eavesdropping risk. For the latter class, the CNN achieves $37.9\%$ recall, compared with $13.8\%$ for Astra and $12.6\%$ for Qwen.

\subsubsection{Precision Performance}
Fig.~\ref{fig:precision} further compares the precision of different methods. For communication spoofing indoors, both agents and the multimodal CNN attain $100\%$ recall. Qwen and Astra achieve precisions of $64.6\%$ and $64.1\%$, respectively, compared with $53.5\%$ for the CNN. For sensing spoofing in the same environment, Astra increases precision from the CNN's $65.3\%$ to $69.4\%$ while also increasing recall from $74.7\%$ to $85.3\%$.

This advantage does not extend to all spoofing cases. Outdoors, the multimodal CNN has the highest communication spoofing precision among the three multimodal learning methods, at $62.5\%$. In terms of average precision across classes, Astra attains $51.5\%$ outdoors and $46.1\%$ indoors, compared with $50.3\%$ and $43.0\%$ for the CNN.

\begin{figure}[!t]
    \centering
    \includegraphics[width=0.9\linewidth]{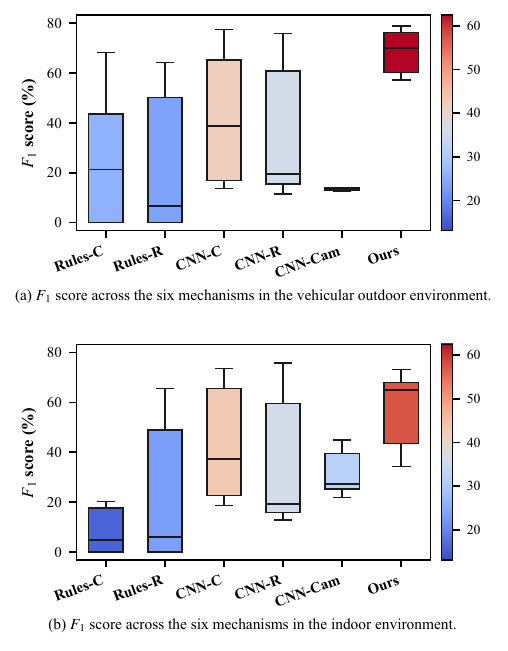}
    \caption{Distribution of $F_1$ scores across the six attack classes for each method. The box gives the interquartile range, the center line is the median, and the color indicates the mean.}
    \label{fig:f1}
\end{figure}

\subsubsection{$F_1$-Score Performance}
Fig.~\ref{fig:f1} summarizes the per-attacker $F_1$ scores across the six attacks. Among the single-modality baselines, CNN-C achieves the highest outdoor mean at $41.2\%$, whereas CNN-R leads indoors at $36.1\%$. In particular, a specialist may perform well on attacks that are directly observable in its own modality but deteriorate substantially when the relevant feature appears in another modality. For example, CNN-C achieves an outdoor $F_1$ score of $78.8\%$ for communication spoofing but only $16.2\%$ for sensing spoofing. For CNN-R, the ordering is reversed, with $16.4\%$ for communication spoofing and $72.2\%$ for sensing spoofing.

With all three modalities, the physical rules attain average $F_1$ scores of $41.0\%$ outdoors and $29.3\%$ indoors. The corresponding CNN scores are $57.9\%$ and $50.7\%$. Astra attains $59.8\%$ and $51.7\%$, respectively. The paired intervals for the gains of 1.9 and 1.0 points both include zero. The differences are larger for individual attacks. For example, Astra improves the indoor $F_1$ score for communication spoofing from $69.0\%$ to $77.7\%$, but its score for communication eavesdropping risk falls from the CNN's $35.8\%$ to $19.2\%$.

\begin{table}[!t]
\centering
\renewcommand\arraystretch{1.12}
\caption{\upshape Average $F_1$ by uplink SNR in the outdoor vehicular environment, in percent.}
\label{tab:snr}
\small
\setlength{\tabcolsep}{3.3pt}
\begin{tabular}{lccccc}
\toprule
\textbf{SNR (dB)} & \textbf{Frames} & \textbf{Rules} & \textbf{CNN} & \textbf{Qwen} & \textbf{Astra} \\
\midrule
$<0$         & 163 & 44.5 & 59.7 & \best{63.3} & 61.6 \\
$[0,5)$      & 204 & 43.5 & 59.1 & \best{62.4} & 61.8 \\
$[5,10)$     & 111 & 33.9 & 48.9 & 50.7 & \best{52.0} \\
$\geq 10$    & 103 & 37.3 & 59.9 & \best{61.0} & 60.2 \\
\bottomrule
\end{tabular}
\end{table}

\subsubsection{Impact of Dynamic Channel Conditions}
Table~\ref{tab:snr} compares the four methods over different uplink SNR ranges at the same roadside BS. We use the outdoor deployment since all indoor test frames have an SNR above $10$~dB. Each range covers all six attack classes, and the decision thresholds remain fixed across ranges. Below $0$~dB, Qwen and Astra achieve average $F_1$ scores of $63.3\%$ and $61.6\%$, respectively, compared with $59.7\%$ for the CNN and $44.5\%$ for the physical rules. All four methods attain their lowest scores between $5$ and $10$~dB, where Astra leads the CNN by 3.1 percentage points. At $10$~dB and above, the gap narrows to 0.4 points. The ranges contain different frames, so the scores also reflect changes in scene geometry and attack composition.

\begin{figure}[!t]
    \centering
    \includegraphics[width=\linewidth]{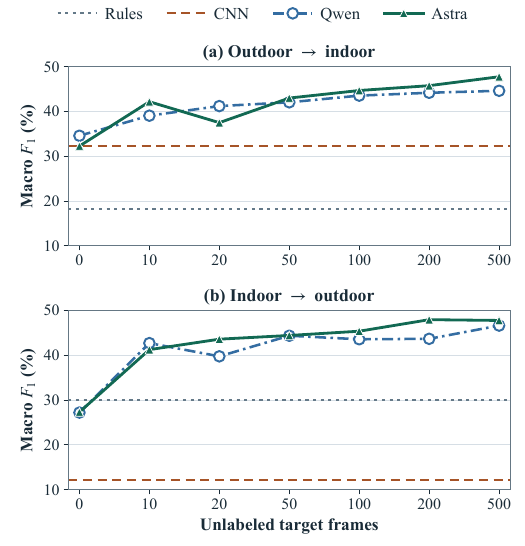}
    \caption{Average $F_1$ versus the number of unlabeled target frames available to the agents. Zero denotes direct transfer. The CNN and physical rules remain fixed.}
    \label{fig:adapt}
\end{figure}

\subsection{Adaptation Across Deployments}
\label{subsec:adapt}

Fig.~\ref{fig:adapt} compares the proposed framework with the multimodal CNN and the physical rules after a change of deployment. We use 400 labeled source frames and keep the source thresholds fixed. At zero observations, each method processes the current target frame without any prior target data. The CNN and the physical rules remain fixed.

We then provide each agent with 10, 20, 50, 100, 200, or 500 unlabeled target frames. Each window starts from the same source knowledge. We average the adapted scores equally over the six window sizes and three seeds. We measure the gain from adaptation against the same agent at zero observations and the relative loss against each method's own source score. No method uses target labels or retraining. We compute differences before rounding.

In Fig.~\ref{fig:adapt}(a), outdoor-to-indoor transfer reduces the average $F_1$ score of the multimodal CNN from $57.9\%$ to $32.3\%$, a relative loss of $44.3\%$. The physical rules suffer a larger loss of $55.4\%$, from $41.0\%$ to $18.3\%$. Astra also achieves $32.3\%$ on direct transfer. Adaptation raises its score by 11.2 points to $43.5\%$, leaving a relative loss of $27.3\%$ from its outdoor score of $59.8\%$. Qwen improves from $34.6\%$ to $42.4\%$. The gains of Astra and Qwen over the frozen CNN are 11.2 and 10.2 percentage points, with paired $95\%$ intervals of $[5.9,15.8]$ and $[4.8,14.8]$ points, respectively.

For indoor-to-outdoor transfer in Fig.~\ref{fig:adapt}(b), the CNN drops from $50.7\%$ to $12.2\%$, a relative loss of $76.0\%$. The physical rules attain $30.0\%$, slightly above their indoor score of $29.3\%$. Even before adaptation, Astra and Qwen achieve $27.3\%$ and $27.2\%$, respectively. Adaptation raises their scores to $45.1\%$ and $43.5\%$, leaving a relative loss of $12.8\%$ for each agent. Their gains over the frozen CNN are 32.9 and 31.3 percentage points, with paired $95\%$ intervals of $[29.8,35.7]$ and $[28.3,34.0]$ points, respectively. Astra already leads the CNN by 15.1 points on direct transfer. Adaptation contributes a further 17.7 points. The paired $95\%$ intervals for Astra's adaptation gains are $[6.8,14.9]$ points indoors and $[14.9,20.6]$ points outdoors.

The false-alarm rates also depend on the direction of transfer. After the move indoors, Astra achieves $11.7\%$, compared with $20.4\%$ for the CNN and $27.9\%$ for the physical rules. The relative reduction over the rules is $58.1\%$. After the move outdoors, the CNN achieves a lower false-alarm rate than Astra ($7.8\%$ versus $9.2\%$), but its average recall is only $13.2\%$, compared with $51.6\%$ for Astra.

With 10 unlabeled outdoor frames, Astra and Qwen achieve $41.3\%$ and $42.7\%$, respectively. At 500 frames, the corresponding scores reach $47.8\%$ and $46.6\%$. Indoors, however, Astra's score decreases from $42.2\%$ at 10 frames to $37.5\%$ at 20 frames. Averaged over the six windows, both agents outperform the CNN for two of the three seeds indoors and all three outdoors. The supplementary material shows how these gaps narrow when the CNN uses the same unlabeled observations.

\begin{figure}[!t]
    \centering
    \includegraphics[width=\linewidth]{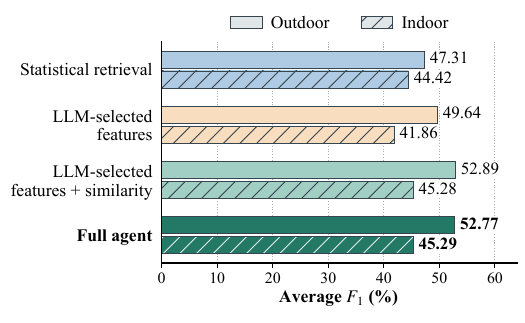}
    \caption{Contributions of physical feature selection and case similarity to attack identification with 40 labeled training frames per deployment. Scores are averaged over three seeds, with equal weights for Astra and Qwen in the LLM variants.}
    \label{fig:ablation}
\end{figure}

\subsection{Ablation Study}
\label{subsec:ablation}

Fig.~\ref{fig:ablation} separates the effect of selecting physical features from that of measuring case similarity with 40 labeled training frames per deployment. Without the LLM, we form two views for each attack using the five measurements with the highest average precision and the five with the largest $|\mathrm{AUC}-0.5|$ on the discovery set. We consider both signs when computing average precision. Initially, we weight the features equally and retrieve the 11 nearest cases by Manhattan distance between feature percentiles. Each case votes in inverse proportion to its distance. We first let the LLM select the physical features and then let it specify the initial similarity measure for the same features. All three variants use the same distance search procedure, weight the two views equally, omit the formulas, and set $\gamma_k=1$ in \eqref{eq:source}. We calibrate each variant separately on the same frames.

Outdoors, replacing the statistically selected features with those chosen by the LLM raises the average $F_1$ score from $47.31\%$ to $49.64\%$. With the same features, the similarity measure specified by the LLM further improves the score to $52.89\%$. The respective gains are 2.33 and 3.25 percentage points, with paired $95\%$ intervals of $[0.81,3.75]$ and $[2.17,4.34]$ points.

Indoors, the score falls from $44.42\%$ to $41.86\%$ with LLM feature selection alone. The paired $95\%$ interval for this change is $[-5.27,0.50]$ points. Changing the similarity measure raises the score to $45.28\%$, a gain of 3.42 points over feature selection alone, with a paired $95\%$ interval of $[1.44,5.52]$ points. Thus, the choice of similarity measure improves identification in both deployments, whereas feature selection alone yields a clear gain only outdoors.

The largest outdoor gain from the similarity measure occurs for communication jamming. Both methods select spectral flatness in every view. The LLM selects cyclic prefix correlation in 11 of 12 views, compared with four of six for statistical selection. The $F_1$ score for this class increases from $66.90\%$ to $69.66\%$ with LLM feature selection and to $78.32\%$ with the LLM similarity measure.

We further evaluate all 32 combinations of the default and LLM settings for feature weights, neighborhood size, scaling, distance metric, and voting kernel. We average the gain from changing each setting over all 120 orders in which the defaults can be replaced. Across the six attacks, feature weights and neighborhood size account for 1.56 and 1.37 points of the outdoor gain, respectively. Indoors, scaling contributes the most at 1.63 points.

The full agent also uses the retained formulas, view weights, and class-specific suppression exponents. Its average $F_1$ scores are $52.77\%$ outdoors and $45.29\%$ indoors, close to those obtained with LLM retrieval alone. Relative to retrieval without the LLM, the gains are 5.46 and 0.87 points, with paired $95\%$ intervals of $[3.68,7.25]$ and $[-2.00,4.21]$ points, respectively. When we vary the initial neighborhood size of the statistical method from three to six, the outdoor gain of the full agent ranges from 3.17 to 4.06 points.

\section{Conclusion}
\label{sec:conclusion}

This work developed a multimodal agentic AI framework for unified attack identification in ISAC systems. The proposed design aligns communication, radar, and camera features in a common spatial representation and exploits cross-modal inconsistencies to expose attacks that are difficult to identify from a single modality. An LLM agent derives identification formulas and selects the measurements used to retrieve similar cases as the channel varies. Experiments with synthesized attacks in outdoor vehicular and indoor pedestrian scenarios from DeepSense~6G show that, with 40 labeled outdoor frames, Astra and Qwen improve the average $F_1$ score over the multimodal CNN by 18.4 and 16.3 percentage points, respectively. In the 40-frame ablation study, allowing the LLM to choose how to compare cases improves the average $F_1$ score over LLM feature selection alone by 3.25 points outdoors and 3.42 points indoors. At 400 frames, both agents achieve higher average $F_1$ scores than the CNN in all four outdoor SNR ranges, although the overall gains within each deployment are small. Across deployments, the agent adjusts retrieval and tests its formulas through physical counterfactual experiments without target labels or retraining. For outdoor-to-indoor transfer, Astra and the multimodal CNN both achieve $32.3\%$ on direct transfer. Adaptation raises Astra's score to $43.5\%$. In the reverse direction, Astra improves from $27.3\%$ to $45.1\%$, whereas the directly transferred CNN achieves $12.2\%$. Thus, the largest relative loss in average $F_1$ occurs after the move indoors for Astra ($27.3\%$) and after the move outdoors for the frozen CNN ($76.0\%$). Further experiments are needed to assess how these gains vary across deployments. The resulting attack and risk indicators can further serve as inputs to downstream security mechanisms, such as secure beamforming, covert transmission, interference suppression, and physical-layer authentication.
%
%

\bibliographystyle{IEEEtran}
\bibliography{reference}

\end{document}